\documentclass[sigconf]{acmart}
\AtBeginDocument{%
  }

\copyrightyear{2026}
\acmYear{2026}
\setcopyright{cc}
\setcctype{by-nc-nd}
\acmConference[SA '26]{SIGGRAPH Asia 2026}{December 01--04, 2026}{Kuala Lumpur, Malaysia}
\acmBooktitle{SIGGRAPH Asia 2026 (SA '26), December 01--04, 2026, Kuala Lumpur, Malaysia}
\acmDOI{10.1145/3829333.3847963}
\acmISBN{979-8-4007-2839-6/2026/12}

\begin{document}

\title{Interpretable Dynamics for Physics-Aware Character Animation}

\author{Bruno Roy}
\authornote{\texttt{bruno.roy@autodesk.com}}
\affiliation{%
  \institution{Autodesk Research}
  \city{Montreal}
  \state{Quebec}
  \country{Canada}
}

\renewcommand{\shortauthors}{Roy et al.}

\begin{abstract}
Generative video models produce realistic human motion but do not explicitly represent the physical quantities that govern it, limiting their applicability to controllable visual-effects animation. We introduce a physics-based video model that learns an interpretable physical-state and force representation in motion space from generated video observations. A pretrained conditional video model first synthesizes photorealistic sequences from pose and text, while a compact diffusion-based decoder predicts physical states, contact constraints, and reaction forces from paired video and simulation data. The recovered dynamics are blended with the original animation to produce physically grounded motion corrections while preserving artist-authored motion. Qualitative and quantitative results demonstrate improved foot-ground interactions and motion style transfer, highlighting the potential of large video models to bridge photorealistic generation with interpretable physics-based animation.
\end{abstract}


\begin{teaserfigure}
 \includegraphics[width=\textwidth]{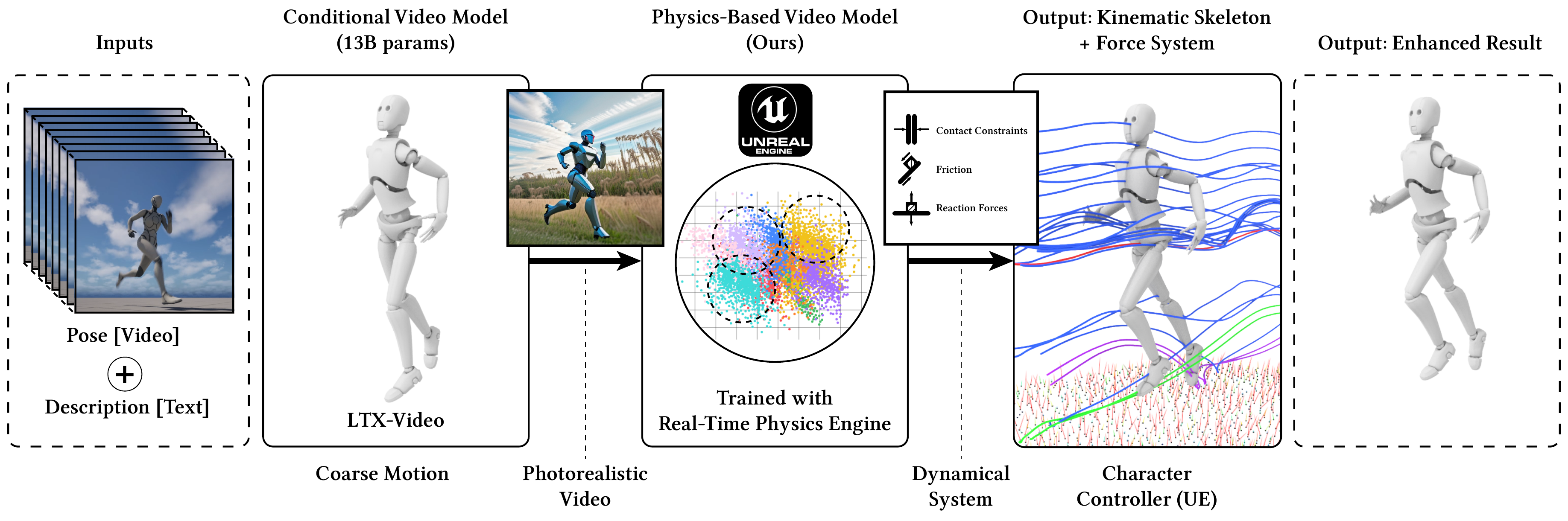}
  \caption{We leverage photorealistic sequences generated by a large video model to train a diffusion-based video model that recovers partial physical-state representations, which are then used to produce physically grounded motion enhancements.}
  \Description{}
  \label{fig:teaser}
\end{teaserfigure}

\maketitle

\section{Introduction}

Character animation for visual effects, games, and interactive content must satisfy several objectives that are often in tension. Motion should be visually expressive, physically credible, controllable, and easy to edit. Data-driven motion models provide increasingly strong priors over human movement~\cite{tevet2023human}, while rigid-body simulation provides explicit mechanisms for contact, momentum, and reaction forces~\cite{featherstone2008}. In production, however, neither component is sufficient by itself. Purely kinematic generation can exhibit foot skating, penetration, implausible support, or weak reactions to external events. Fully simulated characters can be expensive to author and tune, and may alter the timing or style of an artist-authored performance.

Large generative video models introduce a complementary source of information. To synthesize coherent video, these models learn broad visual and temporal regularities from large-scale video corpora~\cite{video_diffusion,kong2024hunyuanvideo}. Their outputs can exhibit plausible motion, interaction timing, and context that are difficult to capture in conventional motion-capture datasets. Yet a video generator does not expose an animation-ready representation: pixels do not directly provide generalized coordinates, contact constraints, ground-reaction forces, or an editable controller state. Moreover, recent physical-reasoning benchmarks show that visually strong video generators still fail on many basic physical interactions~\cite{videophy}. Treating a large video model as a replacement for a simulator is therefore neither reliable nor sufficiently interpretable for production animation.

We instead use the video model as an \emph{observation prior}. Given an existing 3D animation, a frozen conditional video generator synthesizes a photorealistic sequence aligned with the pose and textual description. A smaller model, trained from paired video and rigid-body simulation, predicts a partial physical-state representation from the video observation and the already known 3D motion. The recovered contacts and forces are then reintroduced into the original character through a tracking controller. The resulting motion remains anchored to the base animation, while the inferred dynamics act as a controllable correction layer.

This setting differs from the standard monocular reconstruction problem. Methods such as PhysCap~\cite{physcap}, SimPoE~\cite{simpoe}, and PhysPT~\cite{physpt} begin from RGB observations and seek a physically plausible 3D explanation. In our case, the 3D skeleton sequence is already available. Reconstructing it from pixels would discard privileged information and introduce unnecessary ambiguity. We therefore formulate the task as \emph{motion-to-physics}: use generated or observed video to infer physical quantities that are missing from an existing motion representation. This division of labor allows the large model to contribute broad perceptual and temporal priors while the simulator and compact decoder provide interpretable physical structure.

Our technical contributions are:
\begin{itemize}
  \item a video-conditioned, simulator-supervised formulation for recovering a partial physical-state and force representation from a known 3D animation;
  \item a compact conditional diffusion decoder that predicts generalized state, velocity, contact, contact-force, and external-force sequences rather than RGB frames;
  \item a physics-integration mechanism that maps predicted Cartesian forces into generalized forces, applies them through a tracking controller, and exposes the resulting correction as an artist-editable layer; and
  \item an evaluation formulation for contact quality, penetration, force consistency, and motion-style transfer, together with an analysis of ambiguity, controllability, and failure modes.
\end{itemize}

The broader goal is not to claim that a large video model explicitly contains a correct physical simulator. Instead, we study how its learned visual-motion prior can provide complementary evidence to an interpretable dynamics model whose outputs are grounded by simulation.

\section{Related Work}

\subsection{Physics-Aware Human Motion from Video}

Physically plausible motion recovery from monocular video combines visual inference with dynamics constraints. PhysCap~\cite{physcap} first estimates kinematic motion and then refines it using a real-time physics optimization that accounts for contacts, gravity, and biomechanical plausibility. SimPoE~\cite{simpoe} integrates image-based pose estimation with simulated character control, using physics to constrain and improve 3D human-pose estimation. PhysPT~\cite{physpt} learns a physics-aware representation that can refine kinematic motion estimates and infer forces from monocular video. These approaches establish that physics can resolve important failure modes of purely kinematic reconstruction, including penetration, unstable support, and unrealistic force profiles.

Our problem reverses the direction of inference. Instead of asking video to recover an unknown 3D pose, we assume the input animation is known and editable. Video contributes contextual evidence for physical inference, while the base motion provides a strong geometric constraint. This distinction reduces pose ambiguity and changes the desired output from a reconstructed trajectory to an editable correction over an existing trajectory.

\subsection{Physics-Based Character Control}

Physics-based character animation seeks control policies or controllers that follow reference motion while respecting dynamic constraints. DeepMimic~\cite{deepmimic} demonstrates that reinforcement-learning policies can mimic a wide range of reference motions in simulation while responding to perturbations and task objectives. More classical tracking controllers similarly use proportional-derivative feedback, contact constraints, and rigid-body dynamics to reconcile reference motion with simulated behavior. Our method adopts this production-friendly separation: the base animation provides intent, while predicted forces influence a physics layer whose contribution can be attenuated or masked.

Learning-based motion refinement has also been explored in other physical domains. Neural UpFlow~\cite{roy2021neuralupflow} learns scene flow from coarse particle-based liquid simulations and uses predicted displacements to synthesize fine-scale detail while retaining particle-based advection. Although it addresses fluid detail synthesis rather than character control, it shares the broader goal of using learned motion estimates to enrich a simulation while preserving a physics-based representation.

The key difference is how the physical correction is inferred. Rather than optimizing a controller independently for every clip or training a task-specific policy for each skill, we amortize inference in a learned decoder that is conditioned on both the animation and its video observation.

\subsection{Diffusion Models for Motion and Video}

Denoising diffusion probabilistic models provide a flexible generative framework for structured high-dimensional data~\cite{ddpm}. Video diffusion extends these ideas to temporally coherent image sequences~\cite{video_diffusion}, while conditional architectures such as ControlNet demonstrate how strong frozen visual priors can be reused under structured conditioning~\cite{controlnet}. In motion generation, MDM adapts diffusion to human motion and emphasizes geometric objectives such as positions, velocities, and foot contacts~\cite{tevet2023human}. UniMoGen extends diffusion-based motion generation across different skeletons~\cite{khani2025unimogen}, while FunPhase uses a periodic functional autoencoder to represent motion on phase manifolds and produce continuous trajectories~\cite{pegoraro2026funphase}. A recent survey organizes generative motion methods and benchmarks by their underlying modeling approaches~\cite{khani2025survey}.

Our decoder uses diffusion in a different output space. It does not synthesize RGB or free-running pose sequences. Instead, it models a distribution over physically interpretable trajectories conditioned on a known motion and a video observation. This choice is motivated by uncertainty: multiple contact-force histories can be compatible with similar visual motion, so a generative conditional model is preferable to a single deterministic regressor. A flow-matching formulation~\cite{flowmatching} is a natural alternative when continuous-time trajectories or fewer integration steps are desired.

\subsection{Large Video Models as Physical Priors}

Large video models are appealing because modern systems are trained at substantial scale to model diverse scenes, subjects, interactions, and motion patterns~\cite{kong2024hunyuanvideo}. At the same time, VideoPhy shows that current video generators remain inconsistent with physical commonsense~\cite{videophy}. This observation motivates a hybrid use of LVMs: exploit their broad perceptual and motion prior without treating their generated pixels as ground-truth dynamics. In our formulation, physical supervision comes from a simulator, and the large video model remains frozen. The smaller decoder learns which video cues are predictive of simulator-defined states and forces.

\section{Motion and Physical Cues in the Video Prior}

The use of an auxiliary video observation is motivated by the distinction between a kinematic state and the visual-temporal evidence associated with that state. A 3D skeleton provides precise articulated geometry, but it intentionally abstracts away many variables that are visible in an image sequence: the support surface, nearby objects, apparent contact regions, deformations of clothing or soft tissue, motion of manipulated objects, and other contextual signals. A large video model trained to generate temporally coherent observations must model correlations among these signals even when they are not represented as explicit physical variables~\cite{video_diffusion,tong2022videomae}. Our decoder is designed to convert a subset of those correlations into simulator-defined quantities.

\subsection{Local Motion and Temporal Change}

At the lowest level, video contains image-space displacement and temporal derivatives. Consecutive frames reveal the direction and magnitude of apparent motion, while longer windows provide acceleration, deceleration, periodicity, and motion phase. Prior work on video diffusion has shown that temporal latent residuals and cross-frame attention can expose reusable motion information~\cite{jeong2024vmc,pondaven2025ditflow}. These cues are not equivalent to 3D generalized velocity, because they are affected by projection, camera motion, occlusion, and appearance. Nevertheless, they can disambiguate states that are similar in pose space. For example, nearly identical leg configurations can occur immediately before foot strike, during support, or just after toe-off. The corresponding visual evolution differs even when a single pose does not.

This motivates temporal conditioning rather than frame-wise regression. The physical decoder observes a window of video and motion features, allowing it to infer quantities that depend on trajectory context. In particular, $\dot q_t$, contact transitions, and force profiles should be estimated from temporal evidence rather than from an isolated image. Video diffusion models are explicitly trained to capture such temporal coherence~\cite{video_diffusion}, while video representation learning similarly exploits temporal structure to learn transferable features~\cite{tong2022videomae}; these properties make generated observations a useful source of structured variation during training.

\subsection{Relative Motion and Contact Transitions}

For character interaction, relative motion is often more informative than absolute image position. Prior to contact, a hand and object may approach with different velocities; after a stable grasp, their apparent motion becomes strongly coupled. Similarly, a foot transitions from free motion to a near-stationary support relationship with the ground. These changes are observable even when the exact contact force cannot be recovered from pixels.

The decoder can therefore use video as evidence for \emph{contact state} while relying on the simulator to define the corresponding physical target. This is deliberately weaker than claiming that the LVM contains an explicit contact variable. The useful signal may be distributed across spatiotemporal features, attention patterns, and generated appearance; recent motion-transfer work, for example, extracts patch-wise motion directly from cross-frame attention in a pretrained diffusion transformer~\cite{pondaven2025ditflow}. Simulator supervision teaches the compact model which visual-temporal patterns correlate with an active contact and which force distributions are plausible under the configured character and environment.

\subsection{Action Phase and Long-Range Context}

Physical responses also depend on where the character is within an action. A crouched pose could indicate preparation for a jump, recovery after landing, or an unrelated idle motion. The surrounding sequence determines whether vertical impulse should increase, decay, or remain absent. For longer interactions, earlier events constrain later dynamics: once an object is lifted, subsequent motion should remain consistent with carrying it until release. Such dependencies are difficult to encode with local pose features alone.

A large video prior provides a complementary temporal context because its generative task requires maintaining visual and motion continuity across frames~\cite{video_diffusion,kong2024hunyuanvideo}. In our formulation, this context does not directly command the skeleton. Instead, it helps the physics decoder predict state transitions and force corrections that remain compatible with the already known animation. This is particularly relevant when the same nominal action can be realized with different apparent effort, weight, support, or interaction style.

\subsection{Semantics, Appearance, and Entanglement}

The same property that makes video useful also creates a challenge: video representations can entangle motion with appearance, camera, background, illumination, and scene semantics. Motion-customization methods explicitly identify this entanglement as a challenge and introduce temporal or appearance-debiased objectives to isolate motion information~\cite{jeong2024vmc,zhao2024motiondirector}. Only a subset of these variables should influence a physical correction. A model that overfits to texture or identity could learn spurious force associations, while a model that relies on camera motion could misinterpret viewpoint change as character dynamics.

Several aspects of the proposed data construction reduce this risk. First, the known 3D motion is always provided, anchoring geometry independently of image appearance. Second, simulator labels prevent the video model from defining its own notion of physical correctness. Third, generated variants can randomize nuisance appearance while keeping the same physical target, encouraging the decoder to focus on temporally stable cues. Finally, pose-consistency filtering removes cases in which the visual observation diverges too far from the motion that produced the simulator labels.

The resulting hypothesis is modest but testable: large video models need not expose explicit Newtonian state variables to be useful for physics-enhanced animation. It is sufficient that their generated observations contain motion-, interaction-, and context-related regularities that improve a smaller model's prediction of an interpretable simulator state. The most important comparison is therefore not whether the generated video itself is physically perfect, but whether conditioning on it improves the recovered physical representation relative to a decoder that sees the same 3D motion alone.

\section{Problem Formulation and Overview}

Let
\begin{equation}
P=\{p_t\}_{t=1}^{T}
\end{equation}
be an input 3D animation and let $d$ be a textual description. The pose $p_t$ may include root motion and joint rotations in the representation used by the animation system. A frozen conditional video model $G_{\Phi}$ produces an RGB sequence
\begin{equation}
V=G_{\Phi}(P,d)=\{I_t\}_{t=1}^{T}.
\label{eq:video_generation}
\end{equation}
The video provides appearance, scene, interaction, and temporal cues learned from large-scale visual data. Importantly, $V$ contains no privileged simulator state and is not assumed to be physically exact.

A compact decoder predicts
\begin{equation}
\widehat{\mathcal S}
=D_{\theta}(V,P)
=\left\{
\hat q_t,
\hat{\dot q}_t,
\hat C_t,
\hat f_t^{\mathrm{contact}},
\hat f_t^{\mathrm{ext}}
\right\}_{t=1}^{T},
\label{eq:state_prediction}
\end{equation}
where $q_t$ and $\dot q_t$ denote generalized character state and velocity, $C_t$ denotes active contacts, $f_t^{\mathrm{contact}}$ contains contact reaction forces, and $f_t^{\mathrm{ext}}$ contains external-force estimates and their application information.

The representation is deliberately \emph{partial}. We do not require the decoder to identify the complete set of inertial parameters, friction coefficients, or a unique state-transition function. Monocular observations are under-constrained, and many force histories can explain nearly identical image-space trajectories. The decoder instead learns a simulator-conditioned estimate that is sufficient to drive a controllable correction.

At inference time, predicted Cartesian forces are mapped to generalized forces and combined with a tracking controller. The simulator resolves contacts and integrates forward dynamics to produce a corrected motion $q_t^{*}$. The correction is finally blended with the original animation, allowing the physical effect to be controlled by time, joint, body region, or interaction phase.

\section{Simulator-Paired Supervision}

\subsection{Paired Observation and Dynamics Streams}

For every source animation $P$, we construct two synchronized views of the same underlying motion. The visual branch uses Eq.~\eqref{eq:video_generation} to generate a video observation. The physics branch executes the same conditioning motion in a rigid-body simulator and records the corresponding state and force information. Each training example is therefore represented as
\begin{equation}
\left(
V,
P,
q,
\dot q,
C,
f^{\mathrm{contact}},
f^{\mathrm{ext}}
\right).
\label{eq:training_tuple}
\end{equation}

The large video generator is not used to produce physical labels. It provides an observation whose semantics and visual context are conditioned on the motion. Ground truth for the interpretable quantities comes exclusively from simulation. This separation is important because a visually plausible generated clip may still violate physical laws~\cite{videophy}.

\subsection{Alignment and Filtering}

The video and simulator streams share the same source motion and nominal frame index, but they are not guaranteed to match at the pixel level. A generative video model can introduce small deviations in timing, body proportions, silhouette, camera interpretation, or apparent contact location. We therefore treat the supervision as \emph{pose-conditioned simulator supervision} rather than exact pixel-wise physical annotation.

Generated sequences are filtered according to consistency with the conditioning pose. Image-space body landmarks recovered from the generated frames can be compared with the projected source animation, and sequences with large temporal or spatial disagreement are discarded. This filtering prevents the decoder from being trained on cases in which visual evidence contradicts the simulator labels. It also makes the role of video explicit: the model should exploit additional visual-motion evidence without overriding the known motion constraint.

\subsection{Canonicalization and Physical Parameters}

Camera calibration, character scale, skeletal topology, support geometry, mass, and inertial parameters are treated as known simulator quantities during data construction. When character properties vary, they can be provided as conditioning variables or normalized to a canonical representation. Contact forces are expressed in a consistent coordinate frame and associated with body indices and contact locations. Force magnitudes can be normalized by body mass or another scale factor to improve transfer across characters.

This design keeps the learning problem focused on the missing quantities. The decoder need not infer facts that are already known to the animation system, and the simulator remains responsible for enforcing its own collision and friction model.

\section{Interpretable Physical Representation}

The target representation must be expressive enough to alter the animation physically, but compact enough to remain stable and editable. We predict five groups of variables.

\paragraph{Generalized configuration.}
$q_t$ contains the character's generalized coordinates. Depending on the character model, this includes the root transform and articulated joint coordinates. The predicted configuration is not used to replace the base animation wholesale; it provides a physics-aware state estimate and a target for consistency losses.

\paragraph{Generalized velocity.}
$\dot q_t$ captures first-order motion dynamics and constrains temporal evolution. Velocity supervision is useful because visually similar poses can correspond to different phases of an action, while velocity disambiguates whether a limb is approaching, leaving, accelerating, or settling.

\paragraph{Contact state.}
$C_t$ identifies the active contact bodies or end effectors and the corresponding support surfaces. Contact prediction is probabilistic, enabling uncertain transitions around heel-strike, toe-off, or brief interaction events.

\paragraph{Contact reaction force.}
$f_t^{\mathrm{contact}}$ is represented in Cartesian coordinates at each active contact. The associated contact point and body index allow the force to be mapped into generalized coordinates through the corresponding Jacobian.

\paragraph{External force.}
$f_t^{\mathrm{ext}}$ represents forces not explained by the character's active contact with the support surface. Depending on the training data, these can model pushes, impacts, or interaction forces, together with their application locations.

This representation should not be interpreted as a unique inverse-dynamics solution. Without complete knowledge of actuation, contact material, and environment parameters, forces recovered from visual evidence remain ambiguous. Our objective is therefore not exact system identification, but a stable and useful physical correction consistent with the simulator distribution.

\section{Video-Conditioned Physics Decoder}

\subsection{Architecture}

The decoder is a conditional diffusion model operating on physical-state sequences rather than pixels. It receives (i) a temporally encoded video observation, (ii) the input 3D motion, (iii) the diffusion timestep, and (iv) temporal positional information. The video and motion streams can be encoded separately and fused through concatenation or cross-attention before temporal processing. This preserves the distinction between observed image evidence and privileged kinematic input.

Let $s_0$ denote the ground-truth physical sequence corresponding to Eq.~\eqref{eq:training_tuple}. A forward diffusion process produces
\begin{equation}
s_{\tau}=\sqrt{\bar\alpha_{\tau}}s_0
+\sqrt{1-\bar\alpha_{\tau}}\epsilon,
\quad \epsilon\sim\mathcal N(0,I),
\end{equation}
for diffusion step $\tau$. The decoder predicts the clean physical sequence, noise, or a velocity parameterization conditioned on $(V,P,\tau)$. The use of diffusion allows multiple physically plausible explanations to be represented when video cues are uncertain.

\subsection{Learning Objective}

We write the supervision as
\begin{equation}
\mathcal L
=
\lambda_q\mathcal L_q
+\lambda_{\dot q}\mathcal L_{\dot q}
+\lambda_f\mathcal L_f
+\lambda_C\mathcal L_C
+\lambda_{\mathrm{cons}}\mathcal L_{\mathrm{cons}}.
\label{eq:decoder_loss}
\end{equation}
$\mathcal L_q$ and $\mathcal L_{\dot q}$ supervise state and velocity channels, $\mathcal L_f$ supervises contact and external forces, and $\mathcal L_C$ supervises probabilistic contacts. The consistency term captures relationships that are more informative than independent channel regression. In particular, it penalizes substantial contact force during inactive contact, discontinuous force spikes around contact transitions, and force directions that strongly disagree with the support normal or configured contact frame.

The weights in Eq.~\eqref{eq:decoder_loss} balance variables with different physical units and numerical scales. In practice, each channel should be normalized before diffusion, and the reported physical quantities should be recovered by an inverse normalization before entering the controller.

\subsection{Why Condition on Both Video and Pose?}

The known pose sequence already provides accurate articulated geometry and timing. Video contributes complementary evidence: scene context, apparent support, object interaction, motion style, and visual cues that may correlate with momentum or contact transitions. Conditioning only on video would reintroduce the ambiguities of monocular reconstruction; conditioning only on pose would reduce the method to a motion-to-force estimator trained on simulator data. Joint conditioning allows the decoder to learn whether and when the visual prior contributes information beyond the kinematic sequence.

\subsection{Flow-Matching Alternative}

A continuous-time variant can replace diffusion with flow matching~\cite{flowmatching}. Rather than denoising a fixed sequence of discrete noise levels, the model learns a vector field over the physical-state distribution. This may be advantageous for variable frame rates, long sequences, and lower-step inference. The interpretable output representation and downstream controller remain unchanged, so the choice between diffusion and flow matching is primarily an inference and optimization trade-off.

\section{From Predicted Forces to Editable Motion}

\subsection{Jacobian Force Mapping}

For a contact point with position $x_c(q_t)$, the contact Jacobian
\begin{equation}
J_c(q_t)=\frac{\partial x_c}{\partial q_t}
\end{equation}
maps generalized velocity to contact-point velocity. Its transpose maps a Cartesian contact force to generalized force. With an analogous Jacobian $J_{\mathrm{ext}}$ for an external-force application point, the predicted correction is
\begin{equation}
\Delta\tau_t
=
J_c(q_t)^{\mathsf T}\hat f_t^{\mathrm{contact}}
+
J_{\mathrm{ext}}(q_t)^{\mathsf T}\hat f_t^{\mathrm{ext}}.
\label{eq:force_mapping}
\end{equation}
This mapping follows standard rigid-body dynamics~\cite{featherstone2008,murray1994robotic} and makes the learned output interpretable in the coordinate system used by the controller.

\subsection{Tracking Controller}

A proportional-derivative controller tracks the base motion,
\begin{equation}
\tau_t^{\mathrm{track}}
=
K_p e(q_t,q_t^{\mathrm{base}})
+
K_d(\dot q_t^{\mathrm{base}}-\dot q_t),
\label{eq:pd}
\end{equation}
where $e(\cdot,\cdot)$ is a rotation-aware configuration error. The total commanded generalized force is
\begin{equation}
\tau_t
=
\tau_t^{\mathrm{track}}
+\alpha_t\Delta\tau_t,
\label{eq:total_torque}
\end{equation}
where $\alpha_t$ is an artist-editable physical-layer weight. The simulator then advances
\begin{equation}
M(q_t)\ddot q_t+h(q_t,\dot q_t)
=
\tau_t+J_c(q_t)^{\mathsf T}\lambda_t,
\label{eq:dynamics}
\end{equation}
subject to its contact and friction model. Crucially, the learned force is not converted directly into an arbitrary pose displacement; forward dynamics and the simulator contact solution determine the resulting response.

\subsection{Stability and Conflict Resolution}

A learned force estimate can be noisy or inconsistent with the instantaneous simulator state. We therefore treat the decoder as a correction proposal rather than an authority over the physics engine. Predicted forces are clipped to a calibrated range, filtered temporally, and attenuated when the corresponding contact probability is low. When the learned contact state conflicts with the simulator collision state, the simulator takes precedence. Torque and pose-update limits prevent isolated force errors from destabilizing the character.

\subsection{Rotation-Aware Blending}

After forward simulation, the corrected animation is expressed as
\begin{equation}
q_t^{*}=q_t^{\mathrm{base}}\oplus w_t\Delta q_t,
\label{eq:blend}
\end{equation}
where $\oplus$ denotes composition on the character configuration manifold. Root translations can be blended additively, but joint rotations should be composed in a local tangent space. For a base rotation $R_t^{\mathrm{base}}$ and a local exponential-map correction $\Delta r_t$,
\begin{equation}
R_t^{*}
=
R_t^{\mathrm{base}}
\exp\!\left(w_t[\Delta r_t]_{\times}\right),
\label{eq:rotation_blend}
\end{equation}
where $[\cdot]_{\times}$ is the skew-symmetric matrix operator~\cite{grassia1998rotations}. The weight $w_t$ can vary by frame, joint, body region, or contact phase. This supports a common production requirement: physics can be bent without losing the timing and intent of the authored motion.

\section{Training Strategy}

Training uses temporally contiguous windows sampled from paired video-simulation sequences. All renderings or generated variants derived from the same source motion are kept in the same train, validation, or test partition to avoid leakage through near-duplicate kinematics. The large conditional video generator remains frozen; only the compact physics decoder is trained.

The training schedule can be organized from easier to harder supervision. Early iterations emphasize $q$, $\dot q$, and contact classification, which provide dense and stable targets. Force channels and consistency constraints are then introduced or up-weighted once the model has learned temporal alignment. This curriculum is not required by the formulation, but it helps separate representation learning from the more ambiguous force-recovery problem.

Pose and force channels use canonical coordinate frames and dataset-level normalization. The video encoder should preserve temporal information at a rate compatible with the physical sequence; if the LVM and simulator operate at different frame rates, features are resampled to a common temporal grid rather than forcing raw-frame correspondence. During inference, the decoder outputs physical trajectories over the full motion or overlapping windows, after which boundary regions can be blended to avoid discontinuities.

The simulator provides the physical constraints that the video model lacks. Conversely, video provides a broad learned observation prior that may capture scene and motion regularities absent from a purely simulator-trained pose-to-force model. This complementarity motivates the central experimental question: whether video conditioning improves physical inference when the underlying 3D motion is already known.

\section{Evaluation}

\subsection{Protocol and Baselines}

We evaluate physics-based motion correction using three conditions: the uncorrected input animation, an adapted physics-based baseline based on DeepMimic-style tracking~\cite{deepmimic}, and the proposed video-conditioned physical decoder. The baseline uses the same skeletal inputs, character model, simulator configuration, and evaluation motions so that differences primarily reflect the inferred physics signal rather than a change in the underlying character representation.

The existing quantitative evaluation focuses on contact quality, penetration, and tangential contact-force accuracy. These metrics measure complementary aspects of the correction. Contact F1 evaluates event timing; penetration measures geometric plausibility at the support surface; and tangential-force error tests whether the learned correction captures force components that are directly related to slipping and lateral interaction.

\begin{table}[t]
  \centering
  \caption{Quantitative comparison against simulator ground truth, averaged across the evaluated action sequences. Values are retained from the original short paper.}
  \label{tab:results}
  \begin{tabular}{lccc}
    \toprule
    Metric & Input & Baseline & Ours\\
    \midrule
    Contact F1 $\uparrow$ & 0.71 & 0.84 & \textbf{0.96}\\
    Ground penetration (cm) $\downarrow$ & 3.12 & 1.47 & \textbf{0.38}\\
    Tangential-force error (\%) $\downarrow$ & 21.8 & 11.4 & \textbf{4.3}\\
    \bottomrule
  \end{tabular}
\end{table}

\subsection{Quantitative Results}

Table~\ref{tab:results} shows that the proposed correction improves all three reported measures. Contact F1 increases from 0.71 for the input and 0.84 for the adapted baseline to 0.96. Average ground penetration decreases from 3.12~cm in the input to 0.38~cm after correction. Tangential-force error decreases from 21.8\% for the input and 11.4\% for the baseline to 4.3\% for the proposed approach. Taken together, the metrics indicate that the learned correction is not only detecting contact more reliably but also producing force estimates that lead to more plausible support interactions.

The force metric should be interpreted carefully. Monocular evidence does not uniquely determine a force trajectory, and the simulator itself encodes assumptions about body parameters, contact, and friction. The reported error therefore measures agreement with the simulator-conditioned target used to train the model rather than recovery of an observer-independent physical truth.

\begin{figure}[t]
  \centering
  \includegraphics[width=\linewidth]{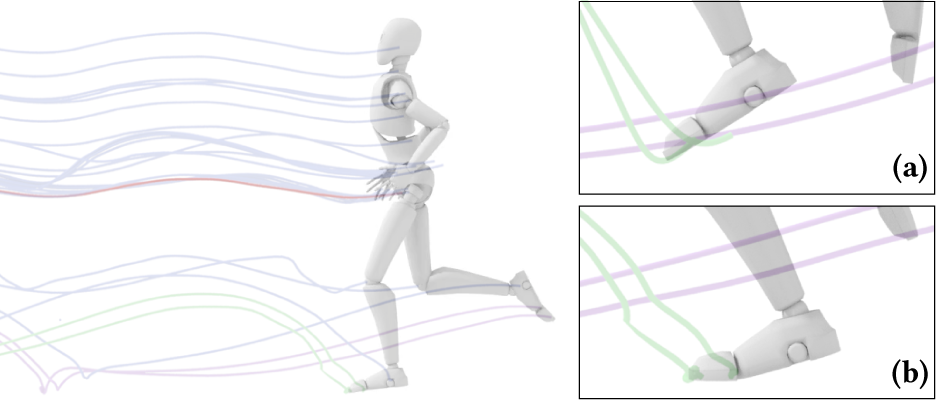}
  \caption{Qualitative evaluation retained from the short paper. Left: transferred center-of-mass motion. Right: toe and foot trajectories around contact for (a) the original and (b) the corrected motion. The corrected motion exhibits a tighter support interaction and reduced ground inconsistency.}
  \Description{Comparison of original and corrected character trajectories, including center-of-mass and foot trajectories near contact.}
  \label{fig:results}
\end{figure}


\subsection{Qualitative Contact Behavior}

Figure~\ref{fig:results} illustrates the effect of the physical correction on foot-ground interaction. The original motion can preserve the high-level pose while exhibiting contact artifacts that are subtle in joint space but visually salient, including sliding, penetration, or insufficient toe response. Because the corrected motion is integrated through contact dynamics, reaction forces can induce local articulation that is difficult to obtain from a simple positional constraint. The base motion still determines timing and intent; physics alters the response around contact.

A complete production evaluation should additionally report foot sliding, contact timing error, center-of-mass trajectory consistency, runtime, and an animator preference study. These measures are included in the supplementary evaluation protocol in Appendix~\ref{app:metrics} and provide a natural path for a larger-scale study without changing the method.

\subsection{Motion Style Transfer}

The inferred physical representation also provides a route to motion-style transfer that does not operate on RGB appearance. We represent style through low-frequency state trajectories, contact timing, center-of-mass behavior, and force profiles. A source sequence contributes selected physical characteristics, while a target sequence supplies the action timing and editable base animation. The target is then simulated under the transferred force or state profile and blended back into the target motion.

This decomposition is useful because it separates \emph{what the character is doing} from \emph{how the action is physically realized}. For example, two locomotion clips can share a similar step sequence while differing in center-of-mass oscillation, impulse at foot strike, lateral loading, or recovery after contact. Transferring those quantities preserves an interpretable connection to dynamics. It also allows the artist to limit the transfer to specific body regions or phases rather than replacing the entire pose trajectory.

\section{Analysis and Discussion}

\subsection{Video Prior on Known Pose}

At first sight, video conditioning may appear redundant because the 3D motion already specifies the character trajectory. The motivation is that pose and video capture different information. A skeleton specifies articulated geometry but omits appearance, scene semantics, apparent support, object context, and many cues correlated with interaction type. A large video model has learned a broad prior over these visual-temporal relationships. By conditioning the physical decoder jointly on pose and video, we ask the smaller model to identify which of those cues are predictive of simulator-defined dynamics.

This formulation also provides an explicit control experiment. Removing the video branch yields a pose-conditioned physics decoder trained on the same simulator labels. Comparing the two isolates the contribution of the video prior. Likewise, replacing generated video with deterministic rendering tests whether gains come from generic image evidence or from the generative model's learned prior. These ablations are especially important because a sufficiently expressive pose-only model may already infer much of the dynamics for common locomotion.

\subsection{Interpretability Versus Completeness}

The predicted state is designed to be useful, not exhaustive. A fully identified physical system would include body inertial parameters, actuator limits, contact materials, environment geometry, friction coefficients, and possibly latent control objectives. Many of these quantities cannot be uniquely recovered from monocular visual evidence. Predicting them all would create an ill-posed learning problem and reduce editability.

Instead, the model predicts quantities that can be inspected and acted upon: contacts, force vectors, state trajectories, and correction weights. This partial representation is sufficient to produce visible changes in support and reaction while leaving the simulator responsible for low-level constraint resolution. The approach therefore trades complete system identification for a practical interface between learned visual priors and a conventional animation stack.

\subsection{LVM Physical Limitations}

A central limitation, and a design principle, is that realistic video generation does not imply correct physical reasoning. LVMs can reproduce statistical regularities such as falling, walking, collision, or support, but they may also produce temporally inconsistent contacts or visually plausible violations of dynamics~\cite{videophy}. For this reason, the video generator is frozen and receives no authority over the final simulation state. It supplies an observation; the physical labels come from simulation; and the final motion is integrated by a physics engine.

This separation also clarifies what is being learned. The compact decoder does not extract literal hidden forces from the LVM. It learns a mapping from a video observation, whose content is shaped by the LVM's prior, and known pose to a simulator-defined physical representation. The method can therefore benefit from visual-motion priors without making an unverifiable claim that the LVM internally represents a unique Newtonian state.

\subsection{Production Control}

The blending weights $\alpha_t$ and $w_t$ expose the learned physics as layers rather than irreversible transformations. They can be keyframed, masked, or exaggerated. A user can retain the original timing while increasing only the ground-reaction effect around selected contacts, or suppress a correction on a limb whose motion is intentionally stylized. This is important for visual effects, where physical plausibility is often a constraint to be selectively satisfied rather than an absolute objective.

\section{Limitations and Future Work}

Force estimation from video is fundamentally non-unique. Predictions depend on the simulator prior, character parameters, rendering assumptions, and the distribution represented during training. Generated observations can deviate from their pose conditioning, creating contradictory evidence between the video and known animation. Filtering reduces but does not eliminate this problem.

The current formulation assumes known skeletal topology, character scale, contact geometry, and simulator configuration. The decoder does not itself guarantee conservation laws, friction-cone feasibility, complementarity, or long-horizon stability. These constraints are only partially represented in the learning loss and are ultimately enforced by the downstream simulator and controller.

The reported evaluation is limited in scale and scope. The existing results focus on single-character motion and ground interaction, with one adapted physics baseline and three primary quantitative metrics. A full validation should include larger action diversity, unseen characters and cameras, pose-only and deterministic-rendering ablations, uncertainty calibration, runtime, longer temporal horizons, and controlled user evaluation with animators.

Future work should extend the representation to object manipulation, multi-character interaction, deformable or moving support surfaces, and morphology changes. A learned uncertainty estimate could modulate the correction strength, allowing the system to fall back toward the base animation when the video evidence is ambiguous. Flow matching may reduce inference cost and offer more natural continuous-time dynamics~\cite{flowmatching}. Finally, direct distillation of motion-relevant temporal representations from large video models could complement the observation-based formulation developed here, potentially reducing the need to render a full RGB sequence at inference time.

\section{Conclusion}

We presented an interpretable framework for using large video models to enhance existing 3D character animation with physics. Rather than reconstructing motion from video or treating a video generator as a simulator, the method uses a frozen LVM to produce an auxiliary observation of a known animation and trains a compact decoder from simulator-paired data to recover states, contacts, and forces. The predicted dynamics are mapped through rigid-body Jacobians, integrated by a tracking controller, and blended with the base animation as an editable correction layer. This separation preserves the strengths of each component: large video models contribute broad visual and temporal priors, simulation contributes explicit physical supervision and constraint resolution, and the original motion remains the source of artistic intent. The reported results demonstrate improved contact consistency, reduced penetration, and lower tangential-force error, while the interpretable representation supports physics-aware style manipulation. More broadly, the approach suggests a practical path for converting perceptual knowledge learned from large-scale video into structured signals that can participate in established animation and simulation workflows.

\bibliography{paper_camera_ready}
\bibliographystyle{ACM-Reference-Format}

\clearpage
\appendix
\label{app:start}

\section{Simulator-Paired Data Construction Details}
\label{app:data}

For each skeletal pose sequence
\[
P=\{p_t\}_{t=1}^{T}
\]
and textual description $d$, the frozen conditional video generator produces
\[
V=G_{\Phi}(P,d).
\]
The generator acts as an observation model rather than a source of physical ground truth. This separation is consistent with diffusion-based video generation as a learned visual and motion prior~\cite{ddpm,video_diffusion}.

The same conditioning motion is executed in a real-time rigid-body simulator. The simulator records the character configuration, generalized velocity, active contacts, contact reaction forces, and any applied external forces. Each paired training sample is represented as
\[
\left(
V,\,
P,\,
q,\,
\dot q,\,
C,\,
f^{\mathrm{contact}},\,
f^{\mathrm{ext}}
\right).
\]

The video and simulation streams share the input pose sequence and frame index. A generative video model may nevertheless introduce small deviations in silhouette, timing, body proportions, camera interpretation, or apparent contact location. The resulting supervision is therefore pose-conditioned simulator supervision rather than exact pixel-level physical annotation.

Generated sequences are filtered according to their consistency with the conditioning motion. Image-space joints recovered from the generated frames are compared with the projected conditioning pose, and sequences with large temporal or spatial deviations are excluded. Camera parameters, character scale, skeletal topology, support geometry, body mass, and inertial properties are treated as known simulator quantities. When these properties vary across characters, they are provided as conditioning variables or normalized to a canonical representation.

\section{Predicted Physical Representation Details}
\label{app:representation}

The compact decoder predicts
\[
\widehat{\mathcal S}
=
D_{\theta}(V,P)
=
\left\{
\hat q_t,\,
\hat{\dot q}_t,\,
\hat C_t,\,
\hat f_t^{\mathrm{contact}},\,
\hat f_t^{\mathrm{ext}}
\right\}_{t=1}^{T}.
\]
Here, $q_t$ contains generalized coordinates, $\dot q_t$ contains generalized velocities, $C_t$ denotes the active contact set, $f_t^{\mathrm{contact}}$ contains Cartesian contact reaction forces, and $f_t^{\mathrm{ext}}$ contains Cartesian external forces and their application locations. Generalized coordinates and Jacobian-based force mappings follow standard rigid-body dynamics notation~\cite{featherstone2008,murray1994robotic}.

The output is a partial physical-state representation rather than a complete recovered dynamical system. The decoder does not explicitly identify a state-transition function, body inertial parameters, or a unique set of forces explaining the observation. Because monocular motion observations are under-constrained, multiple force histories may produce visually similar trajectories. The predicted forces are therefore interpreted as simulator-conditioned estimates used for controllable motion correction.

Contact forces are represented in a common coordinate frame together with their contact locations and associated body indices. Contact labels identify the active body or end effector and the corresponding support surface. Force magnitudes are normalized consistently across the training set to reduce variation caused by character scale and mass.

\section{Force Mapping and Character Controller Details}
\label{app:controller}

For predicted contact and external forces, the corresponding generalized-force correction is
\[
\Delta \tau_t
=
J_c(q_t)^{\mathsf T}\hat f_t^{\mathrm{contact}}
+
J_{\mathrm{ext}}(q_t)^{\mathsf T}\hat f_t^{\mathrm{ext}},
\]
where $J_c$ is the contact-point Jacobian and $J_{\mathrm{ext}}$ is the Jacobian at the external-force application point. The Jacobian-transpose mapping converts Cartesian forces into generalized forces~\cite{murray1994robotic,featherstone2008}.

The force correction is combined with a tracking controller,
\[
\tau_t^{\mathrm{track}}
=
K_p e(q_t,q_t^{\mathrm{base}})
+
K_d\left(\dot q_t^{\mathrm{base}}-\dot q_t\right),
\]
where $e(\cdot,\cdot)$ is a rotation-aware configuration error. The total commanded generalized force is
\[
\tau_t
=
\tau_t^{\mathrm{track}}
+
\alpha_t\Delta\tau_t,
\]
where $\alpha_t$ is an artist-editable force-layer weight.

The simulator advances the rigid-body equations of motion,
\[
M(q_t)\ddot q_t+h(q_t,\dot q_t)
=
\tau_t+J_c(q_t)^{\mathsf T}\lambda_t,
\]
subject to its contact and friction model. Forward integration produces the corrected character state; generalized force is not converted directly into a pose displacement. Related tracking controllers are widely used in physics-based character animation~\cite{deepmimic}.

Controller stability is maintained through bounded torques, clipped force corrections, temporally smoothed predictions, and bounded per-frame pose updates. When a predicted contact conflicts with the simulator state, the simulator contact solution takes precedence over the learned correction.

\section{Rotation-Aware Motion Blending Details}
\label{app:blending}

The final animation is expressed as
\[
q_t^{*}
=
q_t^{\mathrm{base}}\oplus w_t\Delta q_t,
\]
where $\oplus$ denotes composition in the tangent space of the configuration manifold. Root translations are blended additively, while joint rotations are represented as local exponential-map increments~\cite{grassia1998rotations}.

For a base rotation $R_t^{\mathrm{base}}$ and tangent-space correction $\Delta r_t$, the corrected rotation is
\[
R_t^{*}
=
R_t^{\mathrm{base}}
\exp\!\left(w_t[\Delta r_t]_{\times}\right),
\]
where $[\cdot]_{\times}$ is the skew-symmetric matrix operator. Quaternion implementations equivalently compose the base quaternion with the exponential of the weighted rotational increment.

The weight $w_t\in[0,1]$ may vary over time, joint, body region, or contact phase. This allows the inferred physical response to be attenuated, masked, exaggerated, or combined with additional keyframed animation layers.

\section{Physics-Based Decoder and Training Details}
\label{app:decoder}

The decoder is a conditional diffusion model operating on physical-state sequences rather than RGB frames. It receives encoded video observations, the input pose sequence, a diffusion timestep embedding, and temporal positional information. Diffusion models iteratively denoise corrupted target samples~\cite{ddpm}, while video diffusion models provide a related foundation for temporally structured generation~\cite{video_diffusion}.

The decoder predicts continuous state and force channels together with probabilistic contact channels. Its objective is
\[
\mathcal{L}
=
\lambda_q\mathcal{L}_q
+
\lambda_{\dot q}\mathcal{L}_{\dot q}
+
\lambda_f\mathcal{L}_f
+
\lambda_C\mathcal{L}_C
+
\lambda_{\mathrm{cons}}\mathcal{L}_{\mathrm{cons}}.
\]
The terms supervise configuration, velocity, force, and contact prediction. The consistency term penalizes force predictions during inactive contact, temporally discontinuous contact transitions, and force directions inconsistent with the estimated support normal.

A flow-matching formulation provides a continuous-time extension by learning a vector field over physical-state trajectories~\cite{flowmatching}. The diffusion and flow-matching formulations share the same interpretable output representation.

Training examples are sampled as temporally contiguous windows. All rendered variants originating from a single source motion remain in the same dataset split, preventing closely related sequences from appearing in both training and evaluation data. The decoder is trained on paired video-simulation sequences, while the large conditional video generator remains frozen. During inference, the decoder predicts physical states and forces from the generated observation and conditioning pose, after which the real-time controller applies the resulting correction.

\section{Evaluation Metrics}
\label{app:metrics}

The quantitative comparison contains the uncorrected input animation, an adapted physics-based baseline, and the proposed method. ``Input'' denotes the base motion before physics-based correction.

\paragraph{Contact F1.}
Predicted contact probabilities are thresholded and compared with simulator contact labels. Precision, recall, and F1 are evaluated over the same contact bodies and frames:
\[
\mathrm{F1}
=
2\frac{\mathrm{precision}\,\mathrm{recall}}
{\mathrm{precision}+\mathrm{recall}}.
\]

\paragraph{Ground penetration.}
Penetration is computed from the signed distance between evaluated body points and the support surface,
\[
E_{\mathrm{pen}}
=
\frac{1}{N}
\sum_{t,k}
\max\!\left(0,-\phi(x_{t,k})\right),
\]
where $\phi$ is the support-surface signed-distance function. Penetration depth is averaged over the evaluated frames and reported in centimeters.

\paragraph{Tangential-force error.}
For ground-truth and predicted tangential forces, $f_{t,\parallel}^{\mathrm{gt}}$ and $f_{t,\parallel}^{\mathrm{pred}}$, the percentage error is
\[
E_{\parallel}
=
\frac{
\sum_t
\left\|
f_{t,\parallel}^{\mathrm{pred}}
-
f_{t,\parallel}^{\mathrm{gt}}
\right\|_2
}{
\sum_t
\left\|
f_{t,\parallel}^{\mathrm{gt}}
\right\|_2+\epsilon
}.
\]
The $\epsilon$ term is solely used to prevent division by zero.

DeepMimic is a physics-based imitation-learning framework rather than a direct video-to-force estimator~\cite{deepmimic}. In the comparison, it is adapted to use the same skeletal inputs, character model, simulator configuration, and evaluation sequences. Additional analysis should include foot sliding, contact timing, center-of-mass trajectory consistency, runtime, and qualitative animator preference.

\section{Motion Style Transfer Details}
\label{app:style}

Motion style is represented through state trajectories, contact timing, center-of-mass behavior, and force profiles rather than transferred RGB appearance. A source sequence provides low-frequency motion and force characteristics, while a target sequence supplies the action timing and editable base animation.

The transferred result preserves the target action and contact structure while adapting selected state and force trajectories. Style transfer can be evaluated through perceived style similarity, action preservation, physical plausibility, and editability. A kinematic transfer baseline is useful for separating the contribution of predicted forces from purely pose-based style changes.

\section{Extended Limitations}
\label{app:limitations}

Force estimation from monocular video is not unique. Predictions depend on simulator priors, character parameters, and the training distribution. Generated videos may also deviate from their pose conditioning, resulting in inconsistent visual and physical evidence.

The method assumes known skeletal topology, character scale, contact geometry, and simulator configuration. The learned decoder does not by itself guarantee conservation laws, friction-cone feasibility, complementarity, or long-horizon stability. These constraints are partly enforced by the downstream simulator and controller.

Video-generation models remain imperfect at physical reasoning, and existing benchmarks document failures involving interactions, gravity, and temporal consistency~\cite{videophy}. Accordingly, the decoder is interpreted as a physics-supervised model rather than a full physics simulator.

The present scope focuses on single-character motion and ground contact. Multi-character interaction, deformable surfaces, object manipulation, unknown environments, and large morphology changes require additional state representations and supervision.

\end{document}